\documentclass[runningheads]{llncs}
\usepackage[T1]{fontenc}
\usepackage{graphicx}
\usepackage{listings}
\usepackage[dvipsnames]{xcolor}
\usepackage{amsmath}
\usepackage{booktabs}
\usepackage{amssymb}
\usepackage{mathtools}
\usepackage{stmaryrd}
\usepackage{pifont}
\newcommand{\xmark}{\ding{55}}
\usepackage{xspace}
\usepackage{float}
\usepackage{xurl}
\usepackage[linkcolor=black,colorlinks=true,citecolor=black,filecolor=black,urlcolor=black]{hyperref}
\usepackage[misc,geometry]{ifsym}
\usepackage[normalem]{ulem}
\usepackage{orcidlink}

\newcommand{\code}[1]{\lstinline[basicstyle=\sffamily]|#1|} %
\newcommand{\mcode}[1]{\lstinline[basicstyle=\sffamily,mathescape=true]|#1|} %

\newcommand{\gennote}[4][blue]{\textcolor{#1}{$\rule{8pt}{8pt}_\textsf{\scshape\bfseries #2}$ #4}}
\newcommand{\authorcomment}[3]{\expandafter\newcommand\csname#1\endcsname[2][]{\gennote[#3]{#2}{##1}{##2}}}
\authorcomment{marco}{ME}{ForestGreen}
\authorcomment{peter}{PM}{blue}
\authorcomment{hugo}{PM}{Magenta}
\authorcomment{felix}{FW}{orange}
\authorcomment{joao}{JP}{red}

\begin{document}
\title{Making Separation Logic Verification Scale: Strategies and Lessons from a Large-Scale Case Study}
\titlerunning{Making Separation Logic Verification Scale}
\author{Jo\~ao Pereira\inst{1}\orcidlink{0000-0003-4671-4132}$^{(\text{\Letter})}$ \and
Marco Eilers\inst{1}\orcidlink{0000-0003-4891-6950} \and
Felix~A.~Wolf\inst{2}\orcidlink{0000-0002-8573-2387} \and
Peter~M\"uller\inst{1}\orcidlink{0000-0001-7001-2566}}
\authorrunning{J. Pereira, M. Eilers, F. A. Wolf, and P. M\"uller}
\institute{
Department of Computer Science, ETH Zurich, Zurich, Switzerland \\ \email{\{joao.pereira, marco.eilers, peter.mueller\}@inf.ethz.ch}
\and
Neutrality, Geneva, Switzerland, \email{felix@neutrality.ch} 
}

\maketitle              %

\begin{abstract}
SMT-based verifiers make it possible to verify complex
properties of real-world code with a high degree of automation.
This automation comes at a price: as programs and specifications grow,
verification performance becomes a major bottleneck.
Strategies for improving performance have been studied mainly for verifiers
based on verification condition generation, but not 
for separation-logic verifiers, which typically use symbolic execution.

We report on our experience scaling symbolic-execution-based verification in
the VerifiedSCION project, which verified a globally-deployed, performance-optimized
Internet router of about 4,700 lines of concurrent Go code using the Gobra
verifier. We show that the benefits of reducing the SMT solver's verification context carry over to this
setting, both with automatic techniques such as slicing and with manual strategies such as using outline
statements, opaque functions, and isorecursive predicates. We also show that the
configuration of the symbolic-execution engine has a major impact on
performance: whether and when symbolic paths are joined, and which heap
algorithm is used, often decides whether a function verifies in reasonable time.
Finally, we analyze where verification time is spent in the final code base,
both between the symbolic-execution engine and the SMT solver and across
different kinds of proof obligations.
We distill lessons for future verification projects that use
symbolic-execution  verifiers.

\end{abstract}

\section{Introduction}\label{sec:intro}

Software verification has made substantial progress in the past decades, to the point where ambitious verification projects proving complex properties of real-world software are increasingly possible. 
In this context, SMT-based automation is an established way to reduce the proof effort and make verification of programs written in mainstream programming languages practical. 
However, as verified programs and specifications get more complex, SMT-based tools are likely to struggle with performance problems. 
This problem has been studied extensively in verification tools based on verification condition generation (VCG) and first-order logic, such as Dafny~\cite{DBLP:conf/lpar/Leino10} and Verus~\cite{verus-original}, which use predicate transformers (e.g., weakest preconditions) to compute verification conditions, usually on a per-function level. Since verification conditions in this setting are ultimately discharged by the SMT solver, proposed mitigations largely focus on reducing the \emph{verification context} presented to the solver~\cite{shake2024}, helping it focus the proof search on the parts of the problem relevant to the property being verified.

Not all verification tools, however, use VCG\@. In particular, verifiers for separation logic~\cite{DBLP:conf/lics/Reynolds02} often use \emph{symbolic execution} (SE)~\cite{BerdineCO05,DBLP:conf/cav/EilersSM24}. In an SE-based verifier, the work is divided between the SE engine, which traverses symbolic paths, maintains symbolic states and path conditions, and manages branching, and the SMT solver, which is typically invoked repeatedly to answer queries arising during symbolic execution, for example, that a given array access is guaranteed by the known path conditions to be in bounds. Due to this algorithmic difference, existing mitigation strategies for VCG-based tools are not necessarily effective for SE-based verification; moreover, SE might offer additional mitigation strategies that target not only the verification context in the SMT solver but also the interaction between the SE engine and the SMT solver.

In this paper, we report on our experience scaling SE-based verification in the context of the VerifiedSCION verification project~\cite{verifiedscion}. The project verifies 
a globally-deployed implementation 
of a next-generation Internet router written in Go, comprising roughly 4,700 lines of optimized, concurrent code. To the best of our knowledge, it is the largest project to date that proves complex properties for a pre-existing code base not written to be verified. 
We use Gobra~\cite{gobra}, a verifier for Go which is based on implicit dynamic frames~\cite{DBLP:journals/toplas/SmansJP12}, a variant of separation logic~\cite{DBLP:conf/lics/Reynolds02}, and implemented using the Viper verification infrastructure~\cite{DBLP:conf/vmcai/0001SS16}. 
During the project, all specifications and proof annotations were written by hand, without AI support, in a tight loop of editing annotations and re-running the verifier. The verifier's response time therefore directly limited how fast the project progressed, and accelerating it was a major priority. %

We focus on the strategies that \emph{users} of verification tools can apply to address performance challenges, rather than optimizations of the verification tools themselves (for instance, through better proof-search algorithms or SMT-encodings). We explored two kinds of strategies: \emph{verification-context reduction} and \emph{symbolic-execution configuration}. While these strategies were developed and evaluated in the context of this case study, we discuss their implications for SE-based verification more generally.
We make four core contributions:

(1)~We show that \emph{automated verification-context reduction} techniques that have proven successful in VCG-based verifiers can also improve verification times in an SE-based setting. To that end, we adapt an approach for automatically discarding program definitions not required to verify a given program fragment, and extend it to partition a program into multiple verification units so as to minimize the context for each.
We discuss how we used this mechanism in the verification of the router and demonstrate its impact on verification performance.

(2)~We adapt different strategies for \emph{manual verification-context reduction} to a separation logic setting and measure their impact on performance. In particular, we extend Gobra with support for \emph{outline statements}, which allow a code block to be verified separately, as if it were extracted into a separate function. We demonstrate that outline statements can be used in conjunction with established information hiding constructs like opaque pure functions and separation logic predicates as a tool for manually controlling the information available during verification. We also show that these constructs have implications for the symbolic execution itself that go beyond the context reduction that similar constructs can achieve in VCG-based tools.

(3)~We assess the effect on performance of \emph{configuring symbolic execution engines} along two dimensions: We show that both branching behavior and heap algorithms can have a major impact on performance, and describe how we used fine-grained per-function control
of these aspects to enable verification of the most complex parts of the code. 

(4)~We perform the first comprehensive performance evaluation of a verification project for a real-world code base of this size. We analyze the split of verification time between the SE engine and the SMT solver as well as the distribution of verification time between different parts of the code, and categorize SMT query time according to the properties that have to be proved.

We begin in Sec.~\ref{sec:casestudy} by describing the SCION router and the verification case study in more detail. Sec.~\ref{sec:context} discusses verification-context reduction, followed by symbolic-execution configuration in Sec.~\ref{sec:algo}. We evaluate the overall performance characteristics of our code base in Sec.~\ref{sec:observations}, discuss some general takeaways in Sec.~\ref{sec:discussion}, compare with related work in Sec.~\ref{sec:related}, and conclude in Sec.~\ref{sec:conclusion}.

\section{The VerifiedSCION Project}\label{sec:casestudy}

SCION~\cite{scion} is a clean-slate Internet architecture for secure
inter-domain communication between autonomous systems (ASes), in which each
packet carries a cryptographically authorized forwarding path in its header.
The VerifiedSCION project~\cite{verifiedscion} verified the data plane of
SCION's border router, a pre-existing implementation of about
4,700 lines of concurrent Go code. 
An independent team developed this code, optimized
it for throughput, and kept changing it throughout the project.
Restructuring the code to simplify verification, or to make it faster to
verify, was therefore not an option. Apart from three small, local changes that
work around tool limitations, the code was verified as is. All performance
measures discussed in this paper thus act on specifications, annotations, and the configuration of the verifier, never on the code.

\paragraph{The code.}
The router starts one goroutine per network interface. Each goroutine
repeatedly receives a batch of packets, processes them, and sends them on.
Processing a packet is a long sequence of checks and in-place updates of its
header, with early exits on many error paths. To avoid copying and allocation,
the code works directly on the received byte buffer. Decoded header structs
hold slices that alias parts of this buffer, and some header fields are
additionally stored in decoded form. 
Parser objects and other auxiliary
structs are pooled and reused across packets. The code  makes heavy use of Go's structurally-typed
interfaces, closures, and global state.

\paragraph{Verified properties.}
The verification establishes four properties:
\begin{itemize}
  \item safety: memory safety, absence of panics such as out-of-bounds
    accesses and nil dereferences, and race freedom;
  \item termination;
  \item functional correctness of packet parsing, serialization, and header
    manipulation;
  \item compliance of the router's I/O behavior with a protocol model~\cite{igloo} that is
    verified in Isabelle/HOL~\cite{dblp:books/sp/nipkowpw02}, which in turn requires extensive functional reasoning.
\end{itemize}
The network-wide security properties proven for the protocol model, the bugs
discovered in both the protocol and the implementation, and the sound
connection between protocol-level and code-level guarantees are discussed in
detail by Pereira et~al.~\cite{verifiedscion}.

In total, 345 functions across 12 packages were verified, using about 16,700
lines of specifications and annotations, i.e., roughly 3.6 lines per line of
code. A further 2,600 lines are trusted specifications of library code.
Verifying the entire code base sequentially (i.e., using only a single core) takes about 45 minutes on a 2022 MacBook Pro with an M2 Max CPU and 64\,GB of RAM. We used Gobra version 26.02, Viper 26.02, and Z3 4.8.7; all data shown in the remainder of this paper was measured in this configuration.

\paragraph{Verification technology.}
We used Gobra~\cite{gobra}, which encodes Go programs and their
specifications into the Viper intermediate language~\cite{DBLP:conf/vmcai/0001SS16}.
Gobra's logic is based on implicit dynamic frames~\cite{DBLP:journals/toplas/SmansJP12}, a variant of separation logic~\cite{DBLP:conf/lics/Reynolds02}:
Gobra uses 
fractional permissions~\cite{Boyland03} to heap locations to rule out data races and out-of-bounds accesses,
predicates to group permissions and express data structure invariants, 
side-effect-free (\emph{pure}) heap-dependent functions to express data abstraction, 
and lock invariants to describe how goroutines share state.
Protocol compliance is expressed with I/O permissions~\cite{dblp:conf/esop/penninckx0p15}.

We verify the resulting Viper programs with Viper's SE
backend, which symbolically executes each function. Viper's SE engine maintains a symbolic
heap of permission chunks together with a set of path conditions, and
discharges proof obligations by querying the SMT solver Z3~\cite{z3}. It verifies every control flow path separately and performs additional case splits on some disjunctions and implications occurring in specifications (see Sec.~\ref{sec:branching}).

\paragraph{Specification challenges.}
Code can be designed to facilitate specification and verification: data has a unique owner with minimal sharing, maintains a clear set of invariants, and can be abstracted to a mathematical value. Such data can 
be described by a standard separation logic predicate together with such an abstraction,
and each contract can state how a function updates the abstract value. However, the
SCION router was optimized for performance rather than ease of verification, and departs from each of
these principles in ways that complicate specification and verification and, thereby, affect verification performance:
\begin{enumerate}
\item \emph{Overlapping views.} The same packet buffer is viewed  simultaneously by several structs, which cover the header, the path, extensions, and
  the output. Permissions to the elements of a slice are expressed as an
  iterated separating conjunction (ISC) of the
  form \mcode{forall i :: lo <= i < hi ==> acc(\&s[i])}, where \mcode{acc(\&s[i])} designates permission to index \code{i} of the slice \code{s}. Because the views
  overlap, these ISCs must be split, recombined, and resliced at nearly every
  call: the byte-slice predicate alone occurs about 1,000 times in the
  annotations. 
  For the SE engine, reasoning about ISCs requires using specialized
  heap algorithms~\cite{0001SS16}, which in turn yield 
  quantified formulas that the SMT solver must
  instantiate, as we discuss in Sec.~\ref{sec:heap}.
\item \emph{Stages of validity.} The router must handle arbitrary byte
  strings, whereas the protocol model describes only well-formed packets.
  The code's data structures therefore pass through several stages:
  uninitialized, decoded but possibly malformed, valid, and supported by the
  protocol model. In addition, fields may be \code{nil}, and almost every
  operation may fail. Predicates and contracts express these distinctions
  through implications and conditionals, for example permissions that are
  present only if a field is non-\code{nil}, or postconditions that hold
  only if no error occurred. Each of them is a potential case split for the
  symbolic execution, as we will discuss in Sec.~\ref{sec:branching}.
\item \emph{Redundancy and reuse.} The code maintains redundant representations
  of the same data, as bytes in the buffer and as decoded values in structs, and it
  updates these copies separately. Consistency between the copies is temporarily broken inside
  functions. The implementation also reuses 
  path objects 
  from a pool to avoid allocation, requiring 
  permission transfers 
  between different users and the pool.
  As a result, some state and permissions
  cannot be hidden behind closed predicates with abstract values. Instead,
  contracts have to expose fine-grained permissions, aliasing facts, and consistency
  properties. 
  All of this enlarges the verification
  context, i.e., the set of facts the SMT solver sees
  (Sec.~\ref{sec:context}).
\end{enumerate}

\section{Reducing the Verification Context}\label{sec:context}

Prior work has observed that the size of the verification context strongly
affects SMT performance in VCG-based verifiers~\cite{shake2024}. 
In this section, we evaluate the effectiveness of context reduction in a symbolic execution verifier, starting with fully automated techniques and then turning to
manual ones.

\subsection{Automatic Context Reduction}\label{sec:chopper}
During symbolic execution, Viper's SE backend issues many small SMT queries. These queries are solved using the SMT solver's incremental mode; the engine maintains an SMT solver whose context contains all current path conditions, and discharges proof obligations as they come. This mode of interaction is quite different from that in VCG-based verifiers, which typically discharge a single, large proof obligation per verified unit of code.

In addition to the current path conditions, the SMT solver's context includes background theories, uninterpreted functions, and the definitions of functions. Gobra generates a single Viper program per package and makes extensive use of such definitions to encode Go data structures, including arrays and slices, structs, strings, and interfaces. Consequently, every function verified in a package is initially verified in a context containing definitions that may be irrelevant to its proof obligations. Such irrelevant context increases the size of the formulas sent to the SMT solver and therefore has a negative impact on verification performance. 

We extended Viper with a sound, automated \emph{slicing algorithm}. For each Viper member (i.e., every pure function, impure function (called \emph{method} in Viper), and predicate), it conservatively computes a \emph{slice} containing the declarations that may logically affect the member's verification and verifies the member against this slice rather than against the complete program. The analysis tracks syntactic dependencies between parts of Viper members, including fields, pure function and function signatures and bodies, predicate signatures and bodies, and axioms. The slicer then computes the transitive closure of a conservative \emph{may-depend} relation. As a result, definitions that cannot influence the verification result of a member are omitted from its context.

The slicing infrastructure supports two modes. First, users can select a subset of members to verify, in which case Viper constructs a program containing these members and their relevant context. 
This mode was vital during the process of writing and editing specifications and annotations for a given function, since it enabled us to quickly get verifier feedback only for the relevant code.
Second, a program can be partitioned into a bounded number of smaller Viper programs. Viper first constructs a slice for each member with proof obligations and then merges slices heuristically based on their overlap and a simple verification cost estimate. This process minimizes the context of the biggest slices, ensuring that contexts do not grow too large for the SMT solver to handle. 
If all resulting programs are verified, the original program is guaranteed to be correct. This second mode allows a large package to be verified using several smaller contexts.

The Gobra verifier used in our project leverages Viper's slicer by first generating a Viper program and then invoking the slicer on the generated code. This process is automatic and requires no user annotations.

\paragraph{Experience in VerifiedSCION.}
We evaluated automated slicing on the SCION \code{router} package. We configured the slicing infrastructure to partition the package into ten Viper programs and verified each configuration five times. With the best Viper configuration, slicing reduced the average verification time to 2,424 seconds, an 11\% improvement over the unsliced program. 

Interestingly, slicing increased the total number of SMT queries from 1,316,837 to 1,734,664 because declarations such as function and predicate signatures can occur in multiple slices. Nevertheless, the total time spent purely in SMT queries decreased from approximately 2,000 to 1,600 seconds. The number of queries taking at least one second also decreased, from 162 to 91. Thus, in our case study, reducing the context of individual verification tasks outweighed the additional work introduced by verifying multiple overlapping slices.

We can therefore conclude that context reduction is a useful technique for performance improvement in the setting of symbolic execution, despite its very different mode of discharging proof obligations.

\subsection{Manual Context Reduction}

The automatic techniques to reduce the verification context by themselves were not sufficient to obtain reasonable verification times in our project. Therefore, we used three complementary mechanisms to manually control the information available during verification: \emph{outline statements}, \emph{opaque pure functions}, and \emph{isorecursive predicates}. The first allows us to delimit the scope of the symbolic execution, while the latter two control when function definitions and permissions are exposed to the verifier and SMT solver.

\paragraph{Outline statements.}
We introduced \emph{outline statements} in Gobra to split the verification of a function into smaller logical units without changing its implementation. An outline statement is a block of code that is annotated with pre- and postconditions and is verified modularly, as if it were extracted to a separate function (a similar feature was developed independently %
in Dafny~\cite{dafny-opaque-blocks}).
Unlike an extracted function, however, outline statements retain the scope of their enclosing function: local variables and parameters can be accessed and modified directly, without being passed through arguments and return values.
Conceptually, an outline statement provides a localized application of the separation-logic frame rule at the statement level: its precondition specifies the permissions required by the outlined code, while properties of other heap locations %
are framed around automatically. 

Outline statements decouple the verification of the annotated block from its surrounding function, which provides four distinct benefits:

\emph{(1)~The verification context is reduced.}
The code block annotated by an outline statement is fully specified by its pre- and postconditions. 
Thus, we can precisely control what information is available to the verifier inside the outlined block,  allowing us to reduce the verification context without changing the source-level structure of the code.
In addition, this  %
separation allows the automatic context reduction discussed in Sec.~\ref{sec:chopper} to eliminate dependencies independently for each part: when verifying the outlined block, any context relevant only to the surrounding function is pruned, and vice versa.

\emph{(2)~Symbolic execution has to explore fewer symbolic paths.}
Symbolic execution has to explore all control flow paths of a function. Outline statements enable us to reduce the number of these paths: Since the code enclosing an outline statement is verified against the specification of the outline statement, any branching within does not affect the number of paths in the enclosing code, thereby mitigating its (theoretically) exponential growth.
For example, function \code{prepareSCMP} has 17 paths without outline statements, and only 13 with one block outlined, while the outlined block only contains two paths. 
While this difference is relatively small, the reduction was much more significant before we addressed the problem of having too many explored paths in general, which we will describe in Sec.~\ref{sec:branching}.

\emph{(3)~We are able to isolate sources of timeouts.}
Outline statements allow us to identify and isolate proof obligations whose verification takes exceedingly long, which makes it easier to investigate and fix the issue.

\emph{(4)~We expose opportunities for efficient algorithms.}
Since outline statements  depend only on their own specifications, they can be verified independently of and in parallel to their enclosing function. 
Outline statements also allowed us to limit the scope in which ISCs were exposed, which in turn limited where the SE engine had to use the more complex, ISC-specific heap algorithms.

\begin{table}[H]
\caption{Effect of outline statements in the \code{router} package.
We show the number of outlines, the verification time with outlines (VTO) in seconds, the verification time without outlines (VT) in seconds, and the percentage of verification time saved with outlines.}
\label{tab:outlines}
\centering
\setlength{\tabcolsep}{8pt}
\begin{tabular}{l c r r r}
\toprule
\textbf{Function} &
\textbf{\#Outlines} &
\textbf{VTO} &
\textbf{VT} &
\textbf{Time saved} \\
\midrule
\code{AddSvc}          & 2 &  53.53 &  54.03 &  0.9\% \\
\code{Run}             & 1 & 145.56 & 197.23 & 26.2\% \\
\code{closureCall\_Run} & 6 & 532.24 & 585.28 &  9.1\% \\
\code{initMetrics}     & 1 & 154.95 & 152.34 & $-$1.7\% \\
\code{prepareSCMP}     & 1 & 109.94 & 154.45 & 28.8\% \\
\code{processOHP}      & 1 & 162.83 & 192.95 & 15.6\% \\
\code{testRun}         & 1 & 110.53 & 111.90 &  1.2\% \\
\bottomrule
\end{tabular}
\end{table}

By the end of the VerifiedSCION project, the \code{router} package contained 13 outline statements across seven functions, with a further 17 in the rest of the code base. Table~\ref{tab:outlines} compares the verification times of the seven functions containing outline statements, with and without outlines. The table reports the number of outlines, the verification time with outlines (VTO), the verification time without outlines (VT), and the time saved. Note that in these measurements, we verify all code sequentially; the version with outlines could see larger speedups if the outlined code and the surrounding function were verified in parallel.

The effect of outline statements varied across functions. Four of the seven functions were at least 9\% faster with outlines, with the largest improvement of $28.8\%$ for \code{prepareSCMP}, followed by $26.2\%$ for \code{Run}. For \code{initMetrics}, outlining slightly increased verification time, while the remaining functions showed only small improvements. These results indicate that outline statements can provide substantial performance benefits in some cases, even without taking parallelism into account, but their effect is not uniformly positive.

Some outline statements were introduced temporarily to isolate verification errors or timeouts, and were subsequently removed once the corresponding functions were fully verified. Thus, in our experience, outline statements served both as a performance mechanism and as a practical tool for structuring and debugging the verification process.

\paragraph{Opaque definitions.}
We additionally controlled the definitions available to the verifier using \emph{opaque pure functions} and  \emph{isorecursive separation-logic predicates}. Gobra inherits Viper's notion of an opaque pure function, which also exists in other verification tools like Dafny~\cite{dafny-labeled-assertions}: an opaque pure function is treated as uninterpreted, except when its definition is explicitly revealed with a manual annotation. Our automatic context reduction leverages this behavior and omits the body of unrevealed functions, and their dependencies, from the verification context.
We used this mechanism for pure helper functions whose definitions were large or complex but were needed only at a small number of program points. In the VerifiedSCION code base, this fine-grained control was essential: removing the \code{opaque} and \code{reveal} annotations causes verification to time out after six hours instead of verifying in 45 minutes.

Analogous to our use of opaque pure functions to hide complex definitions, we also used separation-logic predicates to hide \emph{permissions} from the verifier. Viper uses an isorecursive predicate semantics, which distinguishes between a predicate and its body~\cite{DBLP:conf/ecoop/SummersD13}; explicit \code{unfold} and \code{fold} ghost statements exchange a predicate for its body, and vice versa. This feature was initially introduced to prevent an SMT solver from unrolling recursive predicates indefinitely, but also allows a developer to control which information is exposed in a proof.

A particularly important example in VerifiedSCION is the handling of permissions for byte slices, which are used extensively for packets and packet headers. Rather than exposing ISCs for all elements of a slice, we introduced the predicate \code{Bytes(s)} to abstract these permissions. This reduced the number of ISCs in the verification context, which was particularly important when several byte slices were simultaneously in scope, since the verifier then has to account for possible overlap. The resulting difference was crucial: replacing all instances of \code{Bytes} by their definitions causes verification to time out after six hours.

These mechanisms can also be combined. In particular, we used \code{Bytes} predicates together with outline statements to restrict the scope in which ISCs were exposed: an outline could require \code{Bytes(s)}, unfold the predicate around the code that accesses the slice, and fold it again before returning to the surrounding function. Outline statements can similarly be combined with opaque pure functions to restrict the scope in which a function definition is revealed, although we did not rely on this combination in the router verification.

Our experience with these mechanisms illustrates several distinct ways in which a developer can control the verification context in an SE-based verifier: by delimiting code segments that are verified modularly
with outline statements, by controlling when definitions are revealed, and by abstracting potentially expensive heap information behind isorecursive predicates. The best choice of mechanism depended on the source of the performance problem in each proof, and we frequently combined them to obtain sufficiently small and manageable verification contexts.

\section{Configuring Symbolic Execution}\label{sec:algo}

The strategies discussed so far manage the verification context available to the verifier, but do not directly change how symbolic execution proceeds. In our case study, we found that the configuration of the symbolic-execution engine itself had a substantial impact on verification performance. This represents a second dimension of performance considerations that is largely absent from work on VCG-based verification, where performance is primarily affected by the size and complexity of individual verification conditions. In symbolic execution, by contrast, verification may be dominated by the number of symbolic paths explored and by the complexity of the symbolic state maintained along each path.

We therefore experimented with configurations of the SE engine that affect two aspects of symbolic execution: branching and heap reasoning. We first consider branching, where reducing the number of symbolic paths can avoid redundant verification work, but joining paths can also make the resulting symbolic states more complex.

\subsection{Branching and Path-Joining} %
\label{sec:branching}

Symbolic execution engines such as those in Viper, VeriFast~\cite{DBLP:conf/nfm/JacobsSPVPP11}, or Gillian~\cite{DBLP:conf/pldi/SantosMAG20} branch when executing control flow branches and when disjunctions in assumptions and proof obligations require case splits. For example, a precondition \code{b ==> acc(x.f)} causes Viper to branch: one case adds \code{b} to the path condition and the resource for \code{acc(x.f)} to the symbolic heap, whereas the other branch adds the path condition $\neg$\code{b} and leaves the symbolic heap unchanged. Disjunctions (especially implications) are extremely common in specifications, for instance, to express cases in the functional behavior, to distinguish between success and error cases, and to express termination conditions. 

In our router specification, a major source of branching is packet validity, which is expressed through many implications whose right-hand sides contain predicates or permissions, as explained in Sec.~\ref{sec:casestudy}. Frequent branching results in a large number of symbolic paths that are verified independently, such that many proof obligations are checked many times in (slightly) different symbolic states; for example, a postcondition has to be proved separately on each symbolic path. This redundancy contributes substantially to the overall verification time
and occurs for the vast majority of established SE-based verifiers~\cite{BerdineCO05,ErnstM19,Dinsdale-YoungP17,SantosMSG19} for separation logic.

The performance penalty of branching can be mitigated by joining symbolic paths.
To investigate the effect, we compared three branching configurations, namely (1)~\emph{pure-only joining}, Viper's default behavior, which joins paths only after evaluating \emph{pure}, i.e., permission-free, conditional expressions; 
(2)~\emph{impure-conditional joining}, which joins paths immediately after evaluating pure or impure expressions; and
(3)~\emph{control-flow joining}, which additionally joins paths after control flow branches.
The latter two configurations merge the symbolic states of the paths being joined. This merge reduces the number of paths, but may make the resulting state more complex: values can become conditional expressions, path conditions are merged under branch guards, and permissions may become conditional on the branch condition.

\begin{table}
\caption{Verification times of the slowest functions of the \code{router} package with different branching configurations. We show the mean verification time (MVT) in seconds, the number of timeouts (TO) of the three runs, and the number of terminal paths (TP), i.e., paths that were never joined.}
\label{tab:eval-joins}
\centering
\setlength{\tabcolsep}{8pt}
\begin{tabular}{lcccc}
\toprule
\textbf{Function} & \textbf{Configuration} & \textbf{MVT} & \textbf{\#TO} & \textbf{\#TP} \\
\midrule
 & Pure-only joining &  - &3 &  - \\
\code{closureCall\_Run} & Impure-conditional joining &  - &3 &  - \\
  & \textbf{Control-flow joining} &  600 &1 &  1 \\
\hline
  & Pure-only joining &  - &3 &  - \\
\code{process} & \textbf{Impure-conditional joining} &  736 &0 &  119 \\
  & Control-flow joining &  - &3 &  - \\
\hline
  & Pure-only joining &  71 &0 &  118 \\
\code{processOHP} & \textbf{Impure-conditional joining} &  20 &0 &  16 \\
  & Control-flow joining &  194 &0 &  1 \\
\hline
  & Pure-only joining &  - &3 &  - \\
\code{processPkt} & \textbf{Impure-conditional joining} &  37 &0 &  23 \\
  & Control-flow joining &  \xmark & \xmark &  \xmark \\
\hline
  & Pure-only joining &  28 &0 &  4 \\
\code{doXover} & \textbf{Impure-conditional joining} &  19 &0 &  2 \\
  & Control-flow joining &  67 &0 &  1 \\
\bottomrule
\end{tabular}
\end{table}

We evaluated these configurations on the five slowest functions of the \code{router} package. Each configuration was run three times with a timeout of 20 minutes. Table~\ref{tab:eval-joins} reports the mean verification time (MVT) in seconds over the runs that did not time out, the number of timeouts (TO) of the three runs, and the number of terminal paths (TP), i.e., symbolic paths that reach the end of the function without being joined earlier.
A dash indicates that no value is available since all three runs timed out, and a~\xmark~indicates that the configuration led to incompleteness, i.e., spurious errors.
We highlight the best configurations that led to the fewest timeouts and best mean verification time in bold.

The results show that the configuration for path joining has a major impact on verification times for long-running functions. Under the default configuration, three of the five functions time out. We cannot count the number of terminal paths for these, but we have observed runs with thousands of paths with longer timeouts. For four of the five functions, impure-conditional joining is the fastest of the three configurations. For two of the functions, it is the only configuration that succeeds within the time limit; for the other two, it leads to substantially shorter verification times than the other two configurations. Additionally joining control-flow branches pays off for only one function (\code{closureCall\_Run}), where this configuration is the only one that succeeds within the time limit.

Interestingly, the configuration that minimizes the number of terminal paths is not necessarily the one with the lowest verification time because joining symbolic states may increase their complexity, as we explained above. For example, for \code{processOHP} and \code{doXover}, joining control-flow branches results in a single terminal path, yet verification times that are higher than for impure-conditional joining. For \code{processPkt}, this configuration introduces spurious verification errors. These results illustrate the trade-off between exploring more paths and maintaining more complex symbolic states. In practice, this makes per-function configuration useful when optimizing verification performance.

\subsection{Heap Algorithms}
\label{sec:heap}

Viper's SE backend provides two algorithms for look-ups in the symbolic heap (besides the specialized algorithm for ISCs~\cite{0001SS16} mentioned earlier), \emph{SE-PS} and \emph{SE-PC}: Both represent the heap as a multiset of \emph{heap chunks}, each of which contains a permission amount and a value for a specific heap location, and are described by Eilers et al.~\cite{DBLP:conf/cav/EilersSM24}. The default, \emph{SE-PS}, which is also used in other SE-based tools like VeriFast,
checks whether the current state holds a given permission amount for a given heap location (e.g., full permission to perform a write operation),  by trying to
find a \emph{single} heap chunk for that location that contains the required amount. The alternative algorithm, \emph{SE-PC}, instead sums up permission amounts over \emph{all} heap chunks for that location, and proves that this sum is sufficient. 

\emph{SE-PS} results in simpler SMT-queries, but requires occasional \emph{state consolidation}, which merges heap chunks for the same locations to obtain the total permission amount. Moreover, \emph{SE-PS} is incomplete in the presence of specific aliasing patterns in the code because its state consolidation merges only chunks whose location is provably equal, whereas the summation in \emph{SE-PC} also uses conditional knowledge from the current state.
Since these aliasing patterns frequently occur in the router code, we initially used \emph{SE-PC} everywhere. We then experimented with selecting \emph{SE-PS} on a per-member basis, motivated by the simpler proof obligations it produces.

In practice, choosing the algorithm manually was difficult because it was not possible to reliably predict whether a member would encounter the problematic aliasing patterns before verifying it. We therefore also experimented with a hybrid strategy that first attempts \emph{SE-PS} and falls back to \emph{SE-PC} when verification fails. Surprisingly, this hybrid strategy performed worse than using \emph{SE-PC} throughout: the average verification time increased from 2,648 to 3,814 seconds, while the number of heap queries increased from 118,911 to 336,608 (resulting from many expensive state consolidation runs while attempting \emph{SE-PS}). The hybrid strategy was also less stable across verification runs.

These results suggest that the choice of heap algorithm can have a substantial impact on verification performance. In our case study, the simpler algorithm \emph{SE-PS} did not provide a consistent performance advantage, and using the more-complete algorithm \emph{SE-PC} throughout proved preferable to attempting to select between them automatically.

\section{Overall Performance Observations}\label{sec:observations}

We now characterize the verification performance of the final VerifiedSCION code base after applying the techniques discussed in the previous sections. We summarize observations about our code base here, and will discuss to what degree they generalize and what lessons they suggest in Sec.~\ref{sec:discussion}.

\emph{Observation~1: The overall verification time is dominated by a small number of members}.
95\% of pure functions (for which only well-definedness and some simple postconditions have to be proved) verify in less than 2 seconds and 95\% of impure functions (for which we typically prove much stronger functional correctness properties) in less than 9 seconds, while a small number of impure functions dominate the total verification time. 
In particular, \code{closureCall_Run} and \code{process} take 849 and 770 seconds, respectively. These two functions are central to the router implementation and were among the main performance bottlenecks during the verification effort.

\emph{Observation~2: SMT solving is the dominant source of verification time, but symbolic execution itself requires a non-negligible share}.
Across the entire package, the verifier performs 1,316,837 SMT queries, which account for 77\% of the total verification time. The remainder is spent in the SE engine itself, managing symbolic state, and simplifying terms so that simple SMT queries can be avoided entirely. 

\emph{Observation~3: The vast majority of SMT queries are inexpensive}.
The 99$^{\mathrm{th}}$ percentile of query times is below 27 milliseconds, and only 162 queries take more than one second, with the longest taking 11 seconds. These measurements characterize the final code base, in which all members verify successfully; queries associated with failed verification attempts can take substantially longer.

\emph{Observation~4: Time in the SMT solver is spent mostly on heap reasoning and path pruning}.
When categorizing SMT queries by type, we observe that heap-related proof obligations account for 1,578 seconds, or 77\% of the time spent in SMT solving. Path infeasibility checks, which are performed on every branch to attempt to prune impossible paths early (73,479 queries in total), account for a further 349 seconds, or 17\%. Queries for functional correctness and well-definedness properties account for only the remaining 6\%, even though our project proved complex functional behavior, in particular, compliance with a formally-specified security protocol. 

\emph{Observation~5: Heap reasoning is particularly costly for ISCs}.
Of the 162 SMT queries that take more than one second, 148 are heap-related, and 141 involve ISCs. Although there are only 17,519 heap queries involving ISCs, compared with 101,392 heap queries that do not, the former account for 683 seconds of SMT time, compared with 895 seconds for the latter. Thus, ISC-related queries are substantially more expensive on average.

\emph{Observation~6: For some members, path pruning queries dominate verification time}.
For example, the predicate \code{Mem_DataPlane} contains nine impure implications; checking its well-definedness has by far the highest number of terminal paths among predicates. Most of its verification time is spent pruning infeasible paths generated by these implications. The same effect occurs when this predicate is unfolded in pure functions: the slowest pure functions temporarily explore many paths even though they ultimately have only a single terminal path, and more than 11 seconds of their verification time is spent on path-feasibility checks.

These measurements characterize the performance bottlenecks that remain in the final verification. 
They show that verification time is not primarily determined by a small number of exceptionally expensive SMT queries. Rather, it results from the interaction of two cost drivers: symbolic execution can generate large numbers of paths and corresponding proof obligations, while heap-related obligations, particularly those involving ISCs, can be substantially more expensive to discharge.

\section{Lessons Learned}\label{sec:discussion}
We believe that many of our observations about verification performance, as well as our experience with different performance-improvement measures, will carry over to similar verification projects. In this section, we discuss the lessons we draw from the VerifiedSCION case study and their implications for other projects using SE-based verifiers.

\emph{Lesson~1: Performance optimization is effective.}
Our results from Secs.~\ref{sec:context} and~\ref{sec:algo} show that the performance measures we applied were essential to the success of the verification effort. In particular, information hiding through opaque pure functions and predicates, appropriate path-joining configurations, and avoiding expensive heap algorithms, especially for ISCs, were frequently necessary to make verification terminate within a reasonable time. Automated context reduction provided additional, if smaller, improvements, while outline statements allowed us to address specific performance problems locally. More broadly, our experience clearly shows that performance in an SE-setting depends not only on reducing the verification context, but also on configuring how symbolic execution explores paths and reasons about the heap.

\emph{Lesson~2: Apply performance optimizations selectively.}
The distribution of verification times (Observation~1 in Sec.~\ref{sec:observations}) shows that highly automated, SMT-based verification of separation logic was effective for the vast majority of the code in our code base. Most functions verified quickly, while a small number of complex members accounted for a disproportionate share of the total verification time. These complex parts, which represent only a small fraction of the code, nevertheless required more deliberate specification and information hiding to achieve good performance. This suggests that a useful approach for large verification projects is to retain high automation for most code while applying targeted, potentially less automated techniques to the most challenging parts. Depending on the project, these techniques might include a more restrictive use of automation or even interactive proofs.

\emph{Lesson~3: Reduce heap reasoning.}
A key observation in our measurements is that a large fraction of SMT time is spent reasoning about heap accesses
(Observation~4 in Sec.~\ref{sec:observations}). To some degree, this reflects the complex heap interactions arising from object reuse and overlapping data structures in the SCION code base. However, it may also be partly due to our use of implicit dynamic frames. Unlike standard separation logic, implicit dynamic frames allow heap-dependent expressions and functions to be used both in program code and in assertions. This flexibility was valuable in VerifiedSCION: it allowed us to develop specifications incrementally, first expressing permission constraints in predicates, then defining basic functional invariants in heap-dependent functions depending on those predicates, and finally expressing additional functional properties in further heap-dependent functions. It also allowed us to reuse pure functions that were already present in the implementation directly in specifications. The cost of this flexibility is that permission constraints must be checked for every heap-dependent expression during verification, resulting in a large number of heap queries. Users can decrease the amount of heap reasoning by reducing the size of the symbolic heap (using isorecursive predicates and outline statements), or by expressing specifications over pure mathematical values.

\emph{Lesson~4: Specification patterns have performance implications.}
Our experience shows that performance considerations should influence the specification patterns used in a project. ISCs were essential for verifying the SCION router, allowing us to express complex ownership patterns for packet buffers. However, we could not use ISCs as freely as in smaller verification efforts due to their performance overhead (Observation~5 in Sec.~\ref{sec:observations}). Instead, we had to carefully control where ISCs were introduced and exposed to the verifier, using outline statements, predicates, and other information-hiding mechanisms to restrict their scope. Thus, users of verification tools need to be aware of the performance implications of certain specification patterns, just like programmers need to be aware of hidden performance costs of programming abstractions.
In future iterations of Gobra's and Viper's documentation and teaching material, we are considering making these performance implications more explicit and explaining how information hiding and alternative specification patterns can help avoid expensive reasoning.

\emph{Lesson~5: Experiment with verifier configurations.}
Branching is a major cost driver in symbolic execution. Our results from Sec.~\ref{sec:branching} show that joining paths generally reduces verification time, but joining control-flow branches could also produce more complex symbolic states and substantially increase verification time. 
For heap reasoning, the default algorithm was incomplete for the router's aliasing patterns, while alternative configurations involved their own trade-offs in performance and completeness. These results suggest that defaults that work well for simpler verification problems do not necessarily scale to larger and more complex code bases. In practice, the ability to configure branching and heap reasoning can therefore be important for achieving good verification performance.

\emph{Lesson~6: Use short timeouts for SMT queries.}
Almost all SMT queries in our final verification completed within milliseconds, and none took longer than 11 seconds (Observation~3 in Sec.~\ref{sec:observations}). In contrast, we observed much longer SMT times, and even timeouts, for failing proofs. Except in cases that require exhaustive reasoning, such as some bitvector problems, we suspect that proofs that do not succeed quickly are unlikely to succeed with substantially more time. This suggests that short timeouts for individual SMT queries can improve verification efficiency without sacrificing successful proofs in many practical cases.
This lesson also applies to the pruning of infeasible paths, which most SE-based verifiers perform. Pruning  is clearly worthwhile given the overhead resulting from a large number of symbolic paths, but comes at a substantial SMT query time cost. Short timeouts can help reduce this cost.

\emph{Lesson~7: Performance optimizations improve proof stability.}
While our study focused on verification performance, a closely related concern is \emph{verification instability}: small changes to a program or specification can cause a previously-successful verification to fail, and verification can sometimes be non-deterministic. We observed some instability during the VerifiedSCION project, although it was a lesser obstacle than verification time. Interestingly, the strategies that improved performance in our case study also tended to improve stability. In particular, reducing irrelevant verification context limits the information presented to the SMT solver and may reduce the extent to which unrelated changes affect individual proof obligations. While our observations do not establish a causal relationship between performance optimizations and stability, they suggest that the two concerns can be addressed together. This is consistent with the intuition that smaller and more focused proof obligations are less sensitive to changes in their surrounding context.

\section{Related Work}\label{sec:related}

SMT-based deductive verification has been applied to a number of large projects, including
Ironclad Apps~\cite{HawblitzelHLNPZZ14}, IronFleet~\cite{HawblitzelHKLPR17}, and the AWS authorization engine~\cite{ChakarovGHHHJJL25} in Dafny~\cite{DBLP:conf/lpar/Leino10}, 
HACL*~\cite{ZinzindohoueBPB17} in F*~\cite{fstar},
as well as
Atmosphere~\cite{Chen0ZNB25} and VeriSMo~\cite{ZhouACGHC24} in Verus~\cite{verus-original}. These projects differ from the VerifiedSCION project considered here in three major ways. First, they apply verification condition generation whereas we use symbolic execution, which poses different performance challenges. Second, none of them uses separation logic; instead, they reason about memory using dynamic frames~\cite{Kassios11} (which is fundamentally different from Viper's implicit dynamic frames), an explicit-heap, region-based model, or Rust types. Separation logic imposes different proof obligations and, thus, has different performance characteristics.
Third, they develop the code and proofs \emph{together}, which allows them to avoid various complications and performance bottlenecks by choosing verification-friendly designs. In contrast, we targeted a pre-existing, optimized code base and did not have that freedom. To the best of our knowledge, VerifiedSCION is the largest case study of this kind.

\paragraph{Verification context and SMT performance.}
The importance of the size of the verification context for SMT-based verification has been studied extensively, and many established verification tools like Boogie~\cite{boogie}, Verus, and F* offer automated context reduction. Dafny additionally provides manual mechanisms such as \code{assert-by}, opaque pure functions, and opaque blocks~\cite{dafny-assertby,dafny-labeled-assertions,dafny-opaque-blocks}; Verus provides opaque pure functions, \code{assert-by} statements, and broadcast groups for controlling ambient facts~\cite{verus-original,bai2025tunableautomationautomatedprogram}. Recent work on SPARK similarly combines automated context reduction with mechanisms for manually hiding and revealing definitions~\cite{managing-context-spark}. These approaches are closely related to the context-management techniques we apply in Gobra. In particular, Gobra's \code{outline} statements are similar in purpose to Dafny's opaque blocks, while opaque pure functions provide a corresponding information-hiding mechanism. More generally, techniques such as reducing quantified axioms~\cite{free-facts} and extracting only the context relevant to individual proof obligations~\cite{shake2024} demonstrate that controlling SMT context is an important performance concern across verification architectures.

\paragraph{Verification instability.}
Verification performance is closely related to \emph{verification instability}, where semantically irrelevant changes to an SMT query can substantially change its performance or even its verification result.
Mariposa~\cite{mariposa} introduced a methodology for measuring this phenomenon by applying semantics-preserving mutations to SMT queries. 
Subsequent work showed that irrelevant verification context is a major contributor to instability: SHAKE~\cite{shake2024} identifies and removes irrelevant assertions from SMT queries and reduced instability substantially on the Mariposa benchmarks. Cazamariposas~\cite{cazamariposas} complements these approaches by diagnosing and repairing instability caused by problematic quantified formulas. Our observation that the context- and symbolic-execution strategies that improved performance also tended to improve stability is consistent with this line of work, although we did not systematically measure stability in VerifiedSCION.

\paragraph{Alternative approaches to verification performance.}
Other systems address verification performance by changing the amount or kind of automation used. VeriFast~\cite{DBLP:conf/nfm/JacobsSPVPP11} generally aims for a slightly lower level of proof automation, achieving higher verification performance at the cost of leaving more proof steps to the user. Verus selectively enables expensive decision procedures only where needed~\cite{verus}. Heap reasoning can also be moved from SMT-based automation to more efficient type checking. Linear type systems, for example, have been used to discharge ownership-related obligations~\cite{symplar,linear-dafny}, while uniqueness and immutability types can avoid or simplify heap-related proof obligations~\cite{DBLP:conf/cav/HaakWH26}. These approaches complement our context- and symbolic-execution-based strategies by changing the underlying reasoning required by the verifier.

The choice of heap algorithm itself can also affect verification performance and completeness. Eilers et al.~\cite{DBLP:conf/cav/EilersSM24} systematically study these trade-offs for automated separation-logic verification and compare several heap algorithms, including approaches used in symbolic execution and verification-condition generation. Our experiments similarly examine alternative heap algorithms, but in the context of a large case study and in combination with the other performance considerations arising in symbolic execution.

\paragraph{Path explosion.}
Path explosion has been extensively studied in symbolic execution and model checking, with numerous techniques proposed to limit branching or merge symbolic states~\cite{DBLP:journals/csur/BaldoniCDDF18}. Our work considers this problem in a different setting: modular deductive verification of mainstream-language code using symbolic execution and separation logic. Here, loops are typically summarized by invariants, function calls are handled using specifications rather than explored in their bodies, and heap reasoning is based on permissions and separation-logic abstractions. These differences change both the sources of path explosion and the trade-offs involved in reducing it. We show that path proliferation nevertheless becomes a major performance bottleneck in this setting, and that the default branching behavior of an SE-based verifier need not be appropriate for large verification projects.

\section{Conclusion}\label{sec:conclusion}
We have presented our experience in scaling verification with an automated symbolic execution verifier to a real-world code base. We were able to confirm that performance optimizations for verification condition generators are also effective in this setting. Moreover, we demonstrated the benefits of several strategies that are specific to symbolic execution for separation logic.  We surveyed the performance characteristics of the final project and distilled lessons that we believe will be relevant for future similar verification projects.

\bibliographystyle{splncs04}
\bibliography{bibliography}

\end{document}